\ifdefined\SingleReview
  \def\CLASSINPUTbaselinestretch{2}
  \documentclass[onecolumn,journal,10pt]{IEEEtran}
\else
  \documentclass[journal,10pt]{IEEEtran}
\fi

\ifCLASSINFOpdf
  \usepackage[pdftex]{graphicx}
  \graphicspath{{fig/}}
  \DeclareGraphicsExtensions{.pdf,.png,.jpg,.jpeg}
\else
  \usepackage[dvips]{graphicx}
  \graphicspath{{fig/}}
  \DeclareGraphicsExtensions{.eps}
\fi

\usepackage{cite}
\usepackage{amsmath,amssymb,amsfonts}
\usepackage{bm}
\usepackage{booktabs}
\usepackage{multirow}
\usepackage{makecell}
\usepackage{tabularx}
\usepackage{textcomp}
\usepackage{xcolor}
\usepackage{url}
\usepackage[protrusion=true,stretch=20,shrink=20]{microtype}

\usepackage[hidelinks]{hyperref}
\hypersetup{
  pdftitle={Cross-Frequency Bidirectional Neural Radio-Frequency Radiance Field},
  pdfauthor={Jiani Wu, Yilong Chen, and Jie Xu}
}

\newcommand{\CFBiNeRF}{\texorpdfstring{\mbox{CF-BiNeRF$^2$}}{CF-BiNeRF2}}

\ifdefined\SingleReview\else
\IEEEaftertitletext{\vspace{-2\baselineskip}}

\makeatletter
\renewcommand{\section}{\@startsection{section}{1}{\z@}%
  {1.5ex plus .6ex minus .4ex}{.4ex plus .2ex}%
  {\normalfont\normalsize\centering\scshape}}
\renewcommand{\subsection}{\@startsection{subsection}{2}{\z@}%
  {1.5ex plus .6ex minus .4ex}{.4ex plus .2ex}%
  {\normalfont\normalsize\itshape}}
\makeatother

\fi

\newcommand{\resulttablespacing}{%
  \renewcommand{\arraystretch}{0.98}%
  \setlength{\aboverulesep}{1.2pt}%
  \setlength{\belowrulesep}{1.5pt}%
  \setlength{\tabcolsep}{2.5pt}%
}

\allowdisplaybreaks[4]
\begin{document}
\bstctlcite{wcl:reference-style}

\title{Cross-Frequency Bidirectional\\Neural Radio-Frequency Radiance Field}

\author{Jiani~Wu,
        Yilong~Chen,
        and~Jie~Xu,~\IEEEmembership{Fellow,~IEEE}%
\thanks{J. Wu, Y. Chen, and J. Xu are with the School of Science and Engineering (SSE), the Shenzhen Future Network of Intelligence Institute (FNii-Shenzhen), and the Guangdong Provincial Key Laboratory of Future Networks of Intelligence, The Chinese University of Hong Kong, Shenzhen, Guangdong 518172, China (e-mail: jianiwu1@link.cuhk.edu.cn; chenyilong@cuhk.edu.cn; xujie@cuhk.edu.cn). Y.~Chen and J.~Xu are the corresponding authors.}}

\maketitle

\begin{abstract}
This letter studies the construction of cross-frequency channel state information
(CSI) maps, a specific type of channel knowledge map (CKM),
for single-input multiple-output (SIMO) systems operated at different carrier frequencies with varying
transmitter (Tx) locations. We propose
cross-frequency bidirectional neural radio-frequency radiance fields
(\CFBiNeRF{}). Specifically, the SIMO channel is represented by a
superposition of multipath components. For each component, the
last-bounce propagation and array response are explicitly evaluated at the
queried carrier frequency, while the preceding propagation and local
electromagnetic interactions are captured by an implicit neural field,
which is learned at one frequency and can be adapted to others via
frequency-dependent corrections. These
corrections capture changes in attenuation and response amplitude, while
shared effective delays characterize phase shifts across carriers. We adopt a three-stage training strategy to sequentially learn the neural field and its corrections, and then jointly fine tune all model parameters. Numerical experiments demonstrate improved
angular-spectrum reconstruction over the baselines at unseen transmitter
locations and carrier frequencies.
\end{abstract}


\ifdefined\SingleReview\else \spaceskip=0.33em plus 0.18em minus 0.1em\relax\fi
\section{Introduction}
\label{sec:introduction}
\IEEEPARstart{C}{hannel} knowledge maps (CKMs) have emerged as a promising
technology for enabling environment-aware wireless communications in
sixth-generation (6G) networks~\cite{zeng2021toward,zeng2024tutorial}.
By associating transceiver locations with site-specific channel information,
CKMs can facilitate channel prediction at unobserved locations and reduce
the overhead of real-time channel state information (CSI) acquisition.
Depending on the applications, CKMs may characterize large-scale channel
properties, multipath parameters, or complex CSI~\cite{zeng2024tutorial}. In particular, CSI maps
provide a detailed channel representation by capturing both amplitude
and phase information.

Recently, wireless radiation fields (WRFs) have attracted increasing
attention for CKM construction. By learning propagation characteristics
directly from sparse channel observations in the target scene, WRFs
reduce reliance on the detailed environment models required by ray
tracing and the large-scale training datasets used by some data-driven
methods~\cite{11433407}.
Representative methods include neural radio-frequency (RF) radiance
fields (NeRF$^2$)~\cite{zhao2023nerf2} and wireless radiation field
Gaussian splatting (WRF-GS)~\cite{wen2025wrf}, which employ neural
networks and Gaussian primitives, respectively, for three-dimensional
(3D) CKM construction with one transceiver endpoint fixed. Subsequent
works, including bidirectional wireless Gaussian splatting
(BiWGS)~\cite{zhou2025biwgs} and bidirectional neural RF
radiance field (BiNeRF$^2$)~\cite{wu_binerf2}, extend WRF modeling to
six-dimensional (6D) CKMs with varying transmitter (Tx) and receiver
(Rx) locations. Specifically, BiNeRF$^2$ explicitly models the last-bounce
propagation while implicitly capturing the preceding propagation and
local electromagnetic (EM) interactions through bidirectional geometric
conditioning.

Despite these advances in spatial CKM construction, the above methods
primarily operate at a fixed carrier frequency. In practice, however,
channel information is often required across different carriers, as wireless communication systems are extending to ever-higher frequency bands and wider bandwidth. Although the environment geometry is shared
across carriers, the electromagnetic properties of radio materials can vary
with frequency, affecting reflection, penetration, and
attenuation~\cite{itu2025p2040}. Moreover, even when the propagation
paths remain unchanged, the amplitudes and phases of multipath
components can vary substantially with frequency, resulting in distinct channel responses. A key challenge is therefore to exploit the
shared spatial structure while learning frequency-dependent propagation
responses from CSI observations at a limited set of carriers.

Recent studies have extended WRF modeling to account for
frequency-dependent propagation. Frequency-aware
NeRF$^2$~\cite{zhao2025frequencyaware} enables uplink-to-downlink CSI prediction in wideband frequency-division duplexing (FDD) systems, with its experiments conducted over closely spaced subcarriers. More recently,
\ifdefined\SingleReview\else\looseness=-1\relax\fi cross-frequency Gaussian splatting (XFreq-GS)~\cite{wang2026xfreqgs} enables WRF
reconstruction by sharing Gaussian geometry across carriers and predicting RF attributes at the queried carrier frequency.
However, XFreq-GS does not separately model the characteristics that RF responses may share across carriers, potentially limiting its ability to exploit cross-frequency correlations.

Motivated by this observation, we propose a cross-fre\-quency bidirectional
neural radio-frequency radiance field (\CFBiNeRF{}) for CSI map
construction. Building on the explicit--implicit propagation framework
of BiNeRF$^2$, we explicitly evaluate the last-bounce propagation terms at the queried carrier frequency. For the implicit component, we learn a neural field at a reference carrier frequency and adapt it to other carriers through frequency-dependent corrections. These corrections capture how strongly a given obstacle
attenuates signals at different frequencies, while also scaling the
amplitude of each local response and rotating its phase according to
a shared effective delay. We further adopt a three-stage training strategy to
progressively learn and jointly refine the neural field and its
frequency-dependent corrections. Numerical experiments in three indoor
scenes demonstrate improved angular-spectrum reconstruction over XFreq-GS
at unseen Tx locations and carrier frequencies.

\ifdefined\SingleReview\else \spaceskip=0.25em plus 0.15em minus 0.1em\relax\fi
\section{System Model and Problem Formulation}
\label{sec:system_model}

We consider cross-frequency CSI map construction in a static 3D environment
$\mathcal E$ over a set of carrier frequencies $\mathcal F$. We adopt a
narrowband far-field single-input
multiple-output (SIMO) channel model at each carrier $f\in\mathcal F$.
The system consists of a single-antenna Tx at
$\mathbf p^{\rm tx}\in\mathbb R^3$ and an $N_{\rm ant}$-element uniform
planar array (UPA) at the Rx location $\mathbf p^{\rm rx}\in\mathbb R^3$,
with a fixed array orientation. The environment geometry is shared across
carriers, while the propagation response can vary with frequency.

Following the last-bounce model of BiNeRF$^2$~\cite{wu_binerf2}, each
non-line-of-sight (NLoS) multipath component (MPC) comprises preceding Tx-side propagation and local
EM interactions, followed by last-bounce propagation to the Rx.
Let $r_\ell$ and $(\phi_\ell,\theta_\ell)$ denote the last-bounce
distance and azimuth--elevation angles of arrival, respectively. We use
$\ell=1,\ldots,L$ for the NLoS components and reserve $\ell=0$ for the
line-of-sight (LoS) component, if present, with
$r_0=\|\mathbf p^{\rm tx}-\mathbf p^{\rm rx}\|_2$.

At carrier $f$, the wavelength is $\lambda(f)=c/f$, where $c$ is the speed
of light. The Rx array uses half-wavelength spacing at each carrier.
The $n$-th element of its steering vector
$\mathbf b(\phi,\theta,f)\in\mathbb C^{N_{\rm ant}}$ is given by
\begin{equation}
  [\mathbf b(\phi,\theta,f)]_n
  = e^{-j\frac{2\pi}{\lambda(f)}
    \mathbf u(\phi,\theta)^{\mathsf T}\mathbf r_n(f)},
  \label{eq:array_steering}
\end{equation}
where $\mathbf u(\phi,\theta)=[\cos\theta\cos\phi,
\cos\theta\sin\phi,\sin\theta]^{\mathsf T}$ is the unit vector
in the direction of propagation toward the Rx, and $\mathbf r_n(f)$
is the displacement of the $n$-th array element from the Rx reference
point $\mathbf p^{\rm rx}$. The carrier-dependent channel is expressed as
\begin{equation}
  \mathbf h(\mathbf p^{\rm tx},\mathbf p^{\rm rx},f)
  =\sum_{\ell=0}^{L}\beta_\ell(f)
    \frac{\lambda(f)}{4\pi r_\ell}
    e^{-j2\pi f r_\ell/c}\mathbf b(\phi_\ell,\theta_\ell,f).
  \label{eq:physical_channel}
\end{equation}
Here, $\beta_\ell(f)\in\mathbb C$ captures the preceding Tx-side
propagation and local EM interactions. For a specified last-bounce
geometry, the last-bounce propagation terms and array response are
computed explicitly at the queried carrier. The remaining frequency
dependence resides in $\beta_\ell(f)$, whose amplitude and phase can vary
across carriers due to the preceding propagation and local interactions.

For a given environment $\mathcal E$, we define the cross-frequency CSI map
$Q_{\mathcal E}^{\rm cf}$, which takes the Tx and Rx locations together
with a queried carrier frequency as inputs and returns the corresponding
complex array channel:
\begin{equation}
  Q_{\mathcal E}^{\rm cf}\colon
  (\mathbf p^{\rm tx},\mathbf p^{\rm rx},f)
  \in\mathbb R^3\times\mathbb R^3\times\mathcal F
  \mapsto\mathbf h\in\mathbb C^{N_{\rm ant}}.
  \label{eq:cross_frequency_map}
\end{equation}
To learn this map, we use complex CSI observations collected at selected
training carriers $\mathcal F_{\rm tr}\subseteq\mathcal F$. The training
set is given by
\begin{equation}
  \mathcal D_{\rm tr}
  =\left\{\left(\mathbf p_i^{\rm tx},\mathbf p_i^{\rm rx},f_i,
    \mathbf h_i^{\rm obs}\right)\right\}_{i=1}^{N_{\rm tr}},
  \label{eq:training_set}
\end{equation}
where $N_{\rm tr}$ is the number of observations,
$f_i\in\mathcal F_{\rm tr}$, and
$\mathbf h_i^{\rm obs}\in\mathbb C^{N_{\rm ant}}$ denotes the observed
channel vector. Given $\mathcal D_{\rm tr}$, our objective is to predict
complex CSI at unobserved locations and carrier frequencies, without
path-level MPC parameter supervision. We seek to exploit common spatial
structure across carriers to learn the frequency-dependent propagation
responses that remain unresolved by the explicit model.

\section{Cross-Frequency CSI Map Construction}
\label{sec:method}

\begin{figure*}[!t]
  \centering
  \includegraphics[width=0.9\textwidth]{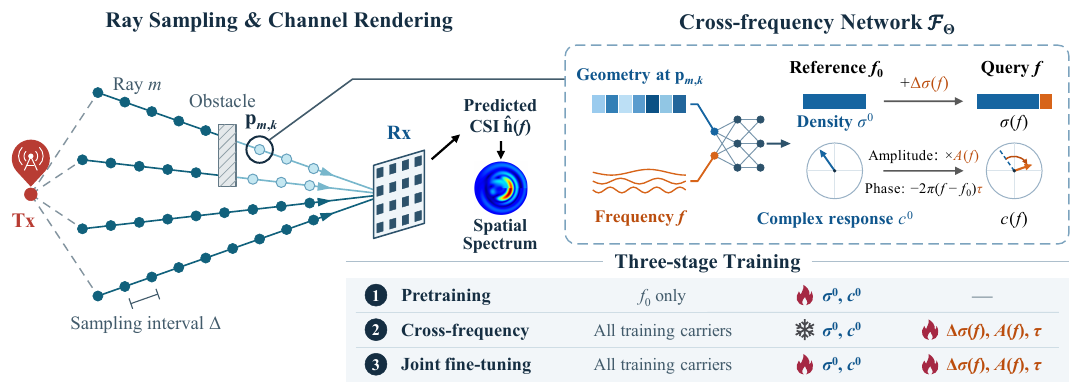}
  \caption{Overview of \CFBiNeRF{} and its three-stage training.
  At each sampled point, the network applies frequency-dependent
  corrections to the reference field at $f_0$ for CSI rendering at $f$.
  Flames and snowflakes denote trainable and frozen parameters, respectively.}
  \label{fig:cross_frequency_pipeline}
\end{figure*}

In this section, we illustrate the \CFBiNeRF{} framework for
cross-frequency CSI map construction, as shown in
Fig.~\ref{fig:cross_frequency_pipeline}.
The basic idea of BiNeRF$^2$~\cite{wu_binerf2} is to explicitly
model the last-bounce propagation while implicitly capturing the
preceding Tx-side propagation and local EM interactions through
a neural field.
Building on this decomposition, \CFBiNeRF{} accounts for the
frequency dependence of the explicit and implicit components
separately.
For the explicit component, we evaluate the last-bounce propagation
terms and the array response at the queried carrier frequency $f$.
For the implicit component, we represent the local RF field at
each sampled point using a shared reference field and
frequency-dependent corrections.

\subsection{Ray Sampling and Channel Rendering}
\label{subsec:channel_rendering}

Since the propagation paths and their associated coefficients
$\beta_\ell(f)$ are unknown, we approximate the channel
in~\eqref{eq:physical_channel} by summing the contributions from
candidate last-interaction points sampled along receive rays.

Specifically, we uniformly sample $N_{\rm rays}$ receive directions
$(\phi_m,\theta_m)$ on an azimuth--elevation grid. Along each ray, we
sample $K$ points $\mathbf p_{m,k}$ at intervals of $\Delta$, ordered
by increasing distance
$r_{m,k}=\|\mathbf p_{m,k}-\mathbf p^{\rm rx}\|_2>0$ from the Rx. For a
given Tx--Rx pair, we use the same directions and points across carriers.
Along each receive ray, the local RF fields jointly determine the complex
coefficients $\hat\beta_{m,k}(f)$  that capture the preceding
Tx-side propagation and local EM interactions. Combining these coefficients with the explicit
last-bounce propagation terms and the array response yields the
predicted array channel
\begin{equation}
  \begin{aligned}
    &\hat{\mathbf h}(\mathbf p^{\rm tx},\mathbf p^{\rm rx},f)
      =\sum_{m=1}^{N_{\rm rays}}\mathbf b(\phi_m,\theta_m,f)\\
    &\qquad\times\left(\sum_{k=1}^{K}
      \hat\beta_{m,k}(f)\frac{\lambda(f)}{4\pi r_{m,k}}
      e^{-j2\pi f r_{m,k}/c}\right).
  \end{aligned}
\label{eq:rendered_channel}
\end{equation}

We model the coefficients $\hat\beta_{m,k}(f)$
in~\eqref{eq:rendered_channel} using a complex response
$c_{m,k}(f)\in\mathbb C$ and an effective density
$\sigma_{m,k}(f)\geq0$ at each sampled point
$\mathbf p_{m,k}$~\cite{wu_binerf2}.
The complex response captures the amplitude and phase effects of the
preceding Tx-side propagation and local EM interaction, while the
effective density characterizes local attenuation along the receive ray.
Each coefficient is obtained by weighting the complex
response with the interval opacity and accumulated transmittance,
\begin{equation}
  \hat\beta_{m,k}(f)=T_{m,k}(f)\alpha_{m,k}(f)c_{m,k}(f),
  \label{eq:rendered_coefficient}
\end{equation}
where the interval opacity $\alpha_{m,k}(f)$ represents the local
interaction weight over a sampling interval of length $\Delta$ and is
determined by the effective density as
\begin{equation}
  \alpha_{m,k}(f)=1-\exp[-\sigma_{m,k}(f)\Delta].
  \label{eq:interval_opacity}
\end{equation}
The accumulated transmittance $T_{m,k}(f)$ accounts for signal
attenuation from $\mathbf p_{m,k}$ to the Rx and is determined by
the effective densities of all intervening intervals.
With~\mbox{$T_{m,1}(f)=1$}, we have
\begin{equation}
  \thickmuskip=3mu \medmuskip=3mu \thinmuskip=2mu
  T_{m,k}(f)=\prod_{j=1}^{k-1}\bigl(1-\alpha_{m,j}(f)\bigr)
    =\exp\!\left[-\Delta\sum_{j=1}^{k-1}\sigma_{m,j}(f)\right].
  \label{eq:ray_transmittance}
\end{equation}

\subsection{Cross-Frequency Decomposition of Local RF Fields}
\label{subsec:propagation_representation}

As shown in~\eqref{eq:rendered_coefficient}--\eqref{eq:ray_transmittance},
the frequency dependence of $\hat\beta_{m,k}(f)$ is governed by the
complex response and the effective density. To exploit cross-frequency
correlations, we select a training carrier $f_0\in\mathcal F_{\rm tr}$
as the reference.

Since the scene geometry is shared across carriers, a given receive ray
intersects the same obstacles at all carrier frequencies. However,
frequency-dependent material properties can cause attenuation to vary at
a given location~\cite{itu2025p2040,hoydis2023sionna_rt}. We therefore
decompose the effective density into a shared reference density and a
frequency-dependent residual,
\begin{equation}
  \sigma_{m,k}(f)=\sigma_{m,k}^{0}+\Delta\sigma_{m,k}(f),
  \label{eq:frequency_dependent_density}
\end{equation}
where $\sigma_{m,k}^{0}$ captures the spatial distribution of obstacles
and their effective attenuation at $f_0$, while $\Delta\sigma_{m,k}(f)$
models the change in effective attenuation at the same location from
$f_0$ to $f$.
Through~\eqref{eq:interval_opacity} and~\eqref{eq:ray_transmittance}, this
residual adjusts both the local interaction weight and the cumulative
transmittance along the ray.

The complex response also varies in amplitude and phase with frequency
due to the preceding Tx-side propagation and local EM interaction.
We further parameterize this response to describe
these two effects separately. A positive relative amplitude factor
$A_{m,k}(f)$ captures amplitude changes caused by frequency-dependent
propagation loss and local EM coupling. Motivated by the use of common
cluster delays across frequency bands~\cite[Sect.~7.6.5]{3gpp38901}, we adopt a
linear-phase approximation for the complex response with a shared
effective delay $\tau_{m,k}$. Relative to the reference carrier $f_0$,
we write
\begin{equation}
  c_{m,k}(f)=c_{m,k}^{0}A_{m,k}(f)
    e^{-j2\pi(f-f_0)\tau_{m,k}},
  \label{eq:frequency_dependent_response}
\end{equation}
where $c_{m,k}^{0}$ is the reference complex response containing the
amplitude and phase at $f_0$.

For a given Tx--Rx pair and candidate point, $\sigma_{m,k}^{0}$,
$c_{m,k}^{0}$, and $\tau_{m,k}$ are shared across carriers, whereas
$\Delta\sigma_{m,k}(f)$ and $A_{m,k}(f)$ depend on $f$. We require
\begin{equation}
  \begin{aligned}
    \Delta\sigma_{m,k}(f_0)&=0,\qquad A_{m,k}(f_0)=1,\\
    \sigma_{m,k}^{0}+\Delta\sigma_{m,k}(f)&\geq0,\qquad A_{m,k}(f)>0.
  \end{aligned}
  \label{eq:frequency_head_constraints}
\end{equation}
These constraints recover the reference fields at $f_0$ and ensure
nonnegative density and positive amplitude scaling across carriers.
At $f=f_0$, \CFBiNeRF{} reduces to the single-frequency field
representation of BiNeRF$^2$~\cite{wu_binerf2}, which supports 6D
CSI map construction with varying Tx and Rx locations.

\subsection{Neural Parameterization}
\label{subsec:network_parameterization}

\begin{figure}[!t]
  \centering
  \ifdefined\SingleReview
    \includegraphics[width=.73\columnwidth]{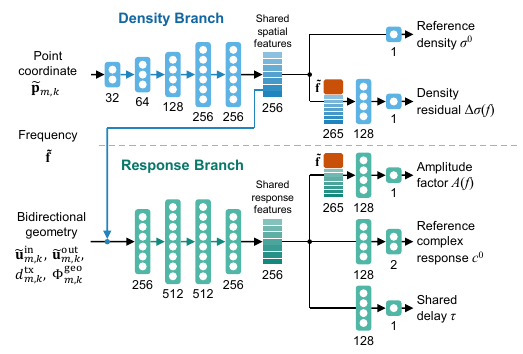}
  \else
    \includegraphics[width=\columnwidth]{crossfreq_network_architecture.pdf}
  \fi
  \caption{Network architecture of \CFBiNeRF{}.}
  \label{fig:network_architecture}
\end{figure}

Based on the decompositions in~\eqref{eq:frequency_dependent_density}
and~\eqref{eq:frequency_dependent_response}, we use the neural network
shown in Fig.~\ref{fig:network_architecture} to predict the five
parameters that determine the effective density $\sigma_{m,k}(f)$ and
complex response $c_{m,k}(f)$. The network mapping is given by
\begin{equation}
  \begin{aligned}
    &[\sigma_{m,k}^{0},\,\Delta\sigma_{m,k}(f),\,c_{m,k}^{0},\,
      A_{m,k}(f),\,\tau_{m,k}]\\
    &\quad=\mathcal F_{\Theta}\!\big(
      \tilde{\mathbf p}_{m,k},
      \tilde{\mathbf u}_{m,k}^{\rm in},
      \tilde{\mathbf u}_{m,k}^{\rm out},
      d_{m,k}^{\rm tx},\,\Phi_{m,k}^{\rm geo},\,\tilde{\mathbf f}
      \big),
  \end{aligned}
  \label{eq:field_mapping}
\end{equation}
where $\Theta$ denotes the trainable weights of the network.

The first five inputs in~\eqref{eq:field_mapping} describe the spatial
and bidirectional geometry and are shared across carriers for a given
Tx--Rx pair and candidate point. Following
BiNeRF$^2$~\cite[eq.~(10)]{wu_binerf2}, we use the candidate coordinate
$\mathbf p_{m,k}$, the Tx-side conditioning direction
$\mathbf u_{m,k}^{\rm in}$, the outgoing direction
$\mathbf u_{m,k}^{\rm out}$ toward the Rx, and the Tx-relative distance
$d_{m,k}^{\rm tx}$. To characterize the angular coupling between the two
directions, we use the half-vector parameterization~\cite{rusinkiewicz1998new}.
The resulting geometric descriptor is
$\Phi_{m,k}^{\rm geo}=(\mathbf v_{m,k}^{h},s_{m,k})$, where
$\mathbf v_{m,k}^{h}={(-\mathbf u_{m,k}^{\rm in}+\mathbf u_{m,k}^{\rm out})/
\|-\mathbf u_{m,k}^{\rm in}+\mathbf u_{m,k}^{\rm out}\|_2}$ and
$s_{m,k}=-(\mathbf u_{m,k}^{\rm in})^{\mathsf T}\mathbf u_{m,k}^{\rm out}$.

We apply positional encoding
$\gamma(\cdot)$~\cite{mildenhall2021nerf,zhao2023nerf2} to the candidate
coordinate and both direction vectors, yielding $\tilde{\mathbf p}_{m,k}$,
$\tilde{\mathbf u}_{m,k}^{\rm in}$, and
$\tilde{\mathbf u}_{m,k}^{\rm out}$, respectively.
For frequency conditioning, we use the dimensionless log-frequency ratio
$\bar f=\ln(f/f_0)$ to avoid large numerical values in Hz and encode it
as $\tilde{\mathbf f}=\gamma_f(\bar f)$.

The network consists of a density branch and a response branch, both
implemented using multilayer perceptrons (MLPs). The density branch
extracts spatial features from the point coordinate alone, allowing the
reference density $\sigma_{m,k}^{0}$ to be shared across Tx--Rx
configurations. The response branch combines these spatial features with
bidirectional geometry to predict the reference complex response
$c_{m,k}^{0}$ and effective delay $\tau_{m,k}$.
Across the two branches, we restrict frequency conditioning to the
density residual and amplitude heads. We then enforce the constraints
in~\eqref{eq:frequency_head_constraints} and reconstruct the effective
density $\sigma_{m,k}(f)$ and complex response $c_{m,k}(f)$
via~\eqref{eq:frequency_dependent_density} and~\eqref{eq:frequency_dependent_response},
respectively, for CSI synthesis.

\subsection{Training Objective and Optimization}
\label{subsec:training}

We adopt a three-stage training strategy for \CFBiNeRF{}, as shown
in Fig.~\ref{fig:cross_frequency_pipeline}. If trained jointly from
scratch, the reference field and its frequency-dependent corrections
may compensate for each other. To mitigate this issue, we first
pretrain the reference field using only CSI observations at $f_0$.
Second, we freeze both backbones and the heads for $\sigma_{m,k}^{0}$
and $c_{m,k}^{0}$. Using observations at all training carriers, we train
only the heads for $\Delta\sigma_{m,k}(f)$, $A_{m,k}(f)$, and $\tau_{m,k}$.
Although the effective delay $\tau_{m,k}$ is shared across carriers,
its estimation requires cross-frequency observations since the phase
factor in~\eqref{eq:frequency_dependent_response} equals one at $f_0$
for any delay.
Finally, we jointly fine-tune all parameters across the training carriers.

We next introduce the loss function used in all three training stages.
We train \CFBiNeRF{} from complex CSI observations through the
differentiable channel renderer in~\eqref{eq:rendered_channel}.
The loss function combines complex channel frequency response (CFR)
reconstruction, log-power, and normalized Bartlett-spectrum losses.
For a minibatch containing $N_{\rm f}$ distinct carriers, the training
objective is
\begin{equation}
  \mathcal L=\frac{1}{N_{\rm f}}\sum_{j=1}^{N_{\rm f}}\Big[
    \mathcal L_{\rm CFR}(f_j)+a\mathcal L_{\rm gain}(f_j)
    +b\mathcal L_{\rm Bartlett}(f_j)\Big],
  \label{eq:training_objective}
\end{equation}
where $f_j$ denotes the $j$-th carrier, and $a$ and $b$ control the weights
of the auxiliary power and spectrum losses. Each component is computed
separately at each carrier, and the resulting losses are averaged equally
across carriers.

For the $N_j$ samples at carrier $f_j$, let $\mathbf h_i^{\rm obs}$ and
$\hat{\mathbf h}_i$ denote the observed and predicted CSI vectors,
respectively. The three loss components are defined as
\begingroup
\setlength{\jot}{0pt}
\begin{equation}
  \begin{aligned}
    \mathcal L_{\rm CFR}(f_j)
      &=\Bigl(\sum_{i=1}^{N_j}\|\hat{\mathbf h}_i-\mathbf h_i^{\rm obs}\|_2^2\Bigr)
        \!\Big/\!\Bigl(\sum_{i=1}^{N_j}\|\mathbf h_i^{\rm obs}\|_2^2\Bigr),\\
    \mathcal L_{\rm gain}(f_j)
      &=\frac{1}{N_j}\sum_{i=1}^{N_j}
        \left(\ln\hat p_i-\ln p_i\right)^2,\\
    \mathcal L_{\rm Bartlett}(f_j)
      &=\frac{1}{N_jN_{\rm ang}}\sum_{i=1}^{N_j}
        \sum_{q=1}^{N_{\rm ang}}
        \left(\hat S_{i,q}-S_{i,q}\right)^2.
  \end{aligned}
  \label{eq:loss_components}
\end{equation}
\endgroup
Here, $p_i=\|\mathbf h_i^{\rm obs}\|_2^2$ and
$\hat p_i=\|\hat{\mathbf h}_i\|_2^2$ are the observed and predicted
received powers. The normalized Bartlett amplitude spectrum $S_{i,q}$ is
obtained from
$|\mathbf b(\phi_q,\theta_q,f_j)^{\mathsf H}\mathbf h_i^{\rm obs}|$~\cite{bartlett1950periodogram},
where $(\phi_q,\theta_q)$ denotes the
receive direction of the $q$-th angular bin and $N_{\rm ang}$ is the
number of bins. The predicted spectrum $\hat S_{i,q}$ is obtained from
$\hat{\mathbf h}_i$ in the same way.
The CFR loss directly supervises complex CSI reconstruction, while the normalized spectrum and log-power losses provide auxiliary constraints on angular structure and the overall received-power scale, respectively.

\begin{table*}[!t]
  \centering
  \caption{Angular-Spectrum Reconstruction at Unseen Test Frequencies}
  \label{tab:cross_frequency_results}
  \resulttablespacing
  \footnotesize
  \begin{tabular*}{\textwidth}{@{\extracolsep{\fill}}ll*{3}{ccc}@{}}
    \toprule
    \multirow{2}{*}{\textbf{Scene}}
      & \multirow{2}{*}{\textbf{Method}}
      & \multicolumn{3}{c}{\textbf{3.5 GHz}}
      & \multicolumn{3}{c}{\textbf{28 GHz}}
      & \multicolumn{3}{c}{\textbf{39 GHz}} \\
    \cmidrule(lr){3-5}\cmidrule(lr){6-8}\cmidrule(lr){9-11}
      & & \textbf{SSIM}$\uparrow$ & \textbf{PSNR (dB)}$\uparrow$ & \textbf{LPIPS}$\downarrow$
      & \textbf{SSIM}$\uparrow$ & \textbf{PSNR (dB)}$\uparrow$ & \textbf{LPIPS}$\downarrow$
      & \textbf{SSIM}$\uparrow$ & \textbf{PSNR (dB)}$\uparrow$ & \textbf{LPIPS}$\downarrow$ \\
    \midrule
    \multirow{3}{*}{Conf.~Room}
      & XFreq-GS
      & 0.7620 & 21.5244 & 0.2347
      & 0.7571 & 21.4700 & 0.2363
      & 0.7589 & 21.5339 & 0.2356 \\
      & BiNeRF$^2$
      & 0.7190 & 20.8714 & 0.1747
      & 0.7142 & 20.7041 & 0.1778
      & 0.7139 & 20.7487 & 0.1757 \\
      & \CFBiNeRF{}
      & \textbf{0.7715} & \textbf{21.8812} & \textbf{0.1659}
      & \textbf{0.7696} & \textbf{21.6989} & \textbf{0.1675}
      & \textbf{0.7739} & \textbf{21.8976} & \textbf{0.1641} \\
    \midrule
    \multirow{3}{*}{Bedroom}
      & XFreq-GS
      & 0.7595 & 21.7766 & 0.2412
      & 0.7614 & 22.0024 & 0.2411
      & 0.7515 & 21.6402 & 0.2479 \\
      & BiNeRF$^2$
      & 0.7410 & 21.8720 & 0.1559
      & 0.7408 & 21.8190 & 0.1582
      & 0.7373 & 21.7621 & 0.1586 \\
      & \CFBiNeRF{}
      & \textbf{0.7761} & \textbf{22.5098} & \textbf{0.1510}
      & \textbf{0.7705} & \textbf{22.0083} & \textbf{0.1559}
      & \textbf{0.7846} & \textbf{22.7184} & \textbf{0.1519} \\
    \midrule
    \multirow{3}{*}{Office}
      & XFreq-GS
      & 0.6998 & 19.7974 & 0.2973
      & 0.7069 & 20.2469 & 0.2910
      & 0.7005 & 19.8835 & 0.2983 \\
      & BiNeRF$^2$
      & 0.6882 & 20.3077 & 0.1948
      & 0.6786 & 20.1511 & 0.1993
      & 0.6787 & 20.0546 & 0.2010 \\
      & \CFBiNeRF{}
      & \textbf{0.7222} & \textbf{20.7665} & \textbf{0.1888}
      & \textbf{0.7257} & \textbf{20.9254} & \textbf{0.1841}
      & \textbf{0.7258} & \textbf{21.1133} & \textbf{0.1856} \\
    \bottomrule
  \end{tabular*}
\end{table*}

\section{Numerical Results}
\label{sec:results}

We conduct experiments in three indoor scenes, namely
Conference Room, Bedroom, and Office, following the scene
selection in NeWRF~\cite{lu2024newrf}.
To focus on cross-frequency prediction, we evaluate \CFBiNeRF{} in a
3D setting with a fixed Rx and varying Tx locations in each scene.
The complex array CSI is generated using Sionna RT~\cite{hoydis2023sionna_rt}
with a $4\times4$ UPA at the Rx, i.e., $N_{\rm ant}=16$.
The six training carriers at 2.4, 5, 6, 26, 37, and 47.2~GHz span a
broad range of frequencies relevant to Wi-Fi~\cite{ieee80211be} and
fifth-generation (5G) New Radio (NR)~\cite{3gpp38104}, with $f_0=26$~GHz as the reference
frequency. The Tx locations are divided into disjoint training and
test sets with an approximate $8{:}2$ ratio. At the unseen Tx locations,
we evaluate the trained model at three unseen carrier frequencies,
namely 3.5, 28, and 39~GHz. Training follows the three-stage procedure
in Section~\ref{subsec:training}.
For each CSI sample, we use a $9\times9$ azimuth--elevation grid with
$N_{\rm rays}=81$ receive rays and sample $K=256$ candidate points along each ray.

\begin{figure}[!t]
  \centering
  \scriptsize
  \newlength{\SpectrumMethodWidth}
  \newlength{\SpectrumDiameter}
  \newlength{\SpectrumCellWidth}
  \newlength{\SpectrumHeaderRule}
  \newlength{\SpectrumFreqRule}
  \setlength{\SpectrumMethodWidth}{28pt}
  \ifdefined\SingleReview
    \setlength{\SpectrumDiameter}{39pt}
  \else
    \setlength{\SpectrumDiameter}{21.5pt}
  \fi
  \setlength{\fboxsep}{0pt}
  \setlength{\fboxrule}{0.4pt}
  \setlength{\SpectrumHeaderRule}{0.7pt}
  \setlength{\arrayrulewidth}{0.5pt}
  \setlength{\SpectrumFreqRule}{0.25pt}
  \setlength{\tabcolsep}{0pt}
  \setlength{\SpectrumCellWidth}{\dimexpr
    (\columnwidth-2\fboxrule-\SpectrumMethodWidth-4.8pt
     -\SpectrumHeaderRule-2\arrayrulewidth-6\SpectrumFreqRule)/9\relax}

  \newcommand{\SpectrumFreq}[1]{\makebox[\SpectrumCellWidth]{#1}}
  \newcommand{\SpectrumFrequencies}{%
    \SpectrumFreq{3.5} & \SpectrumFreq{28} & \SpectrumFreq{39}}
  \newcommand{\SpectrumHead}[1]{{\footnotesize\bfseries #1}}
  \newcommand{\SpectrumKey}{%
    \makebox[\SpectrumMethodWidth]{%
      0\hfill\includegraphics[width=\dimexpr\SpectrumMethodWidth-10.5pt\relax,height=4.5pt]{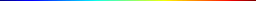}\hfill 1}}
  \newcommand{\SpectrumImage}[2]{%
    \raisebox{\dimexpr-.5\height+.65ex\relax}{%
      \includegraphics[width=\SpectrumDiameter,trim={#1},clip]{#2}}}
  \newcommand{\SpectrumPanel}[2]{%
    \SpectrumImage{#1}{spatial_spectrum/labeled_panels/#2_comparison.png}}
  \newcommand{\SpectrumGT}[1]{%
    \SpectrumPanel{1.92bp 26.88bp 362.16bp 54.72bp}{#1}}
  \newcommand{\SpectrumCF}[1]{%
    \SpectrumPanel{181.92bp 26.88bp 182.16bp 54.72bp}{#1}}
  \newcommand{\SpectrumGS}[1]{%
    \SpectrumPanel{362.16bp 26.88bp 1.92bp 54.72bp}{#1}}
  \newcommand{\SpectrumBi}[1]{%
    \SpectrumImage{0.576bp 0.576bp 0.576bp 0.576bp}{by_frequency/#1_BiNeRF2.png}}
  \newcommand{\SpectrumTriplet}[2]{%
      #1{#2_3.5GHz}
    & #1{#2_28GHz}
    & #1{#2_39GHz}}
  \newcommand{\SpectrumRow}[2]{%
    \parbox[c][\dimexpr\SpectrumDiameter+3pt\relax][c]{\SpectrumMethodWidth}{\centering\bfseries #1}
      & \SpectrumTriplet{#2}{conference_Spot2}
      & \SpectrumTriplet{#2}{bedroom_Spot2}
      & \SpectrumTriplet{#2}{office_oldrx_Spot1}}
  \newcommand{\SpectrumRule}{\noalign{{\color{black!70}\hrule height\arrayrulewidth}}}
  \newcommand{\SpectrumSceneDivider}{\color{black!70}\vrule width\arrayrulewidth}
  \newcommand{\SpectrumFreqDivider}{\color{black!45}\vrule width\SpectrumFreqRule}

  \fcolorbox{black!75}{white}{%
    \begin{tabular}{c!{\color{black!80}\vrule width\SpectrumHeaderRule}
                    *{2}{c!{\SpectrumFreqDivider}c!{\SpectrumFreqDivider}c!{\SpectrumSceneDivider}}
                    c!{\SpectrumFreqDivider}c!{\SpectrumFreqDivider}c}
      \rule[-3.2pt]{0pt}{11.7pt}\hspace{2.4pt}\SpectrumKey\hspace{2.4pt}
        & \multicolumn{3}{c!{\SpectrumSceneDivider}}{\SpectrumHead{Conf.~Room}}
        & \multicolumn{3}{c!{\SpectrumSceneDivider}}{\SpectrumHead{Bedroom}}
        & \multicolumn{3}{c}{\SpectrumHead{Office}}\\
      \noalign{{\color{black!80}\hrule height\SpectrumHeaderRule}}
      \rule[-3pt]{0pt}{10.5pt}$f$ (GHz)
        & \SpectrumFrequencies & \SpectrumFrequencies & \SpectrumFrequencies\\
      \SpectrumRule
      \SpectrumRow{Ground\\truth}{\SpectrumGT}\\
      \SpectrumRule
      \SpectrumRow{XFreq-\\GS}{\SpectrumGS}\\
      \SpectrumRule
      \SpectrumRow{BiNeRF$^2$}{\SpectrumBi}\\
      \SpectrumRule
      \SpectrumRow{CF-\\BiNeRF$^2$}{\SpectrumCF}
    \end{tabular}%
  }
  \caption{Bartlett amplitude spectra for one selected test Tx per scene at
    three unseen carriers.}
  \label{fig:spatial_spectrum_comparison}
\end{figure}

We first evaluate angular-spectrum reconstruction at the three unseen
test frequencies. We use
XFreq-GS~\cite{wang2026xfreqgs} and BiNeRF$^2$~\cite{wu_binerf2} as baselines.
Since XFreq-GS directly predicts angular spectra without providing
complex CSI, we evaluate all three methods in the angular domain for
a fair comparison.
For each test Tx location and carrier, we compare the predicted and
ground-truth angular-spectrum maps using the structural similarity index
measure (SSIM)~\cite{wang2004ssim}, peak signal-to-noise ratio
(PSNR)~\cite{huynhthu2008psnr}, and
learned perceptual image patch similarity (LPIPS)~\cite{zhang2018lpips}.
Higher SSIM and PSNR and lower LPIPS indicate better reconstruction.
For Tables~\ref{tab:cross_frequency_results} and~\ref{tab:bedroom_ablation}, we evaluate
each method after 100,000 training iterations and average the scores
over test Tx locations for each scene and carrier.
Fig.~\ref{fig:spatial_spectrum_comparison} compares the reconstructed
angular spectra with the ground truth at one selected test Tx location
per scene across the three unseen carriers.
\CFBiNeRF{} achieves higher SSIM and PSNR and lower LPIPS than both
baselines across all nine scene--frequency pairs.
By explicitly evaluating the last-bounce
propagation at the queried carrier, \CFBiNeRF{} accounts for
frequency-dependent amplitude and phase changes that affect the
superposition of signal components at the Rx. Meanwhile, the shared
reference field exploits common spatial structure across carriers,
while frequency-dependent corrections capture the remaining variations
in attenuation and complex response.

We next conduct ablation studies in the Bedroom scene to examine the
reference-based frequency decomposition and the three-stage training
strategy. The \emph{w/o
decomposition} variant directly predicts the density and complex response
from geometry and frequency. The \emph{w/o staged training} variant retains
the proposed representation but trains all parameters jointly from scratch.
As shown in Table~\ref{tab:bedroom_ablation}, the full model achieves
higher SSIM and PSNR and lower LPIPS than both variants at all three
test frequencies. The decomposition allows observations at different
frequencies to share a reference field while adapting the propagation
response to each carrier. The staged strategy first establishes this
reference and then learns its frequency-dependent corrections, providing
a stable starting point for joint refinement. These results support the
effectiveness of combining reference-based frequency decomposition with
staged training.

\begin{table}[!t]
  \centering
  \caption{Ablation Study in the Bedroom Scene}
  \label{tab:bedroom_ablation}
  \resulttablespacing
  \footnotesize
  \begin{tabular*}{\columnwidth}{@{\extracolsep{\fill}}clccc@{}}
    \toprule
    \textbf{Frequency} & \textbf{Method} & \textbf{SSIM}$\uparrow$
      & \textbf{PSNR (dB)}$\uparrow$ & \textbf{LPIPS}$\downarrow$ \\
    \midrule
    \multirow{3}{*}{3.5~GHz}
      & w/o decomposition   & 0.7339 & 21.0892 & 0.1709 \\
      & w/o staged training & 0.7622 & 22.0316 & 0.1582 \\
      & \CFBiNeRF{} & \textbf{0.7761} & \textbf{22.5098} & \textbf{0.1510} \\
    \midrule
    \multirow{3}{*}{28~GHz}
      & w/o decomposition   & 0.7443 & 21.7495 & 0.1649 \\
      & w/o staged training & 0.7121 & 20.7039 & 0.1814 \\
      & \CFBiNeRF{} & \textbf{0.7705} & \textbf{22.0083} & \textbf{0.1559} \\
    \midrule
    \multirow{3}{*}{39~GHz}
      & w/o decomposition   & 0.7478 & 21.6558 & 0.1634 \\
      & w/o staged training & 0.7588 & 21.9894 & 0.1682 \\
      & \CFBiNeRF{} & \textbf{0.7846} & \textbf{22.7184} & \textbf{0.1519} \\
    \bottomrule
  \end{tabular*}
\end{table}

\section{Conclusion}
\label{sec:conclusion}

This letter has proposed \CFBiNeRF{} for cross-frequency CSI map
construction. Building on BiNeRF$^2$, we explicitly evaluate last-bounce
propagation at the queried carrier and implicitly model the preceding
propagation and local EM interactions using a shared reference field and
frequency-dependent corrections. These corrections account for changes
in attenuation and response amplitude,
while shared effective delays characterize phase shifts across carriers.
We adopt a three-stage training strategy to stabilize the joint
optimization of the reference field and its frequency-dependent corrections.
Across three indoor scenes, \CFBiNeRF{} consistently outperformed
both XFreq-GS and BiNeRF$^2$ in angular-spectrum reconstruction
at unseen Tx locations and carrier frequencies.
Ablation studies in the Bedroom scene further demonstrated the
benefits of reference-based frequency decomposition and
three-stage training.

\ifdefined\SingleReview\else \spaceskip=0pt\relax\fi
\bibliographystyle{IEEEtran}
\bibliography{IEEEabrv,reference}

\end{document}